\documentclass[conference]{IEEEtran}
\IEEEoverridecommandlockouts

\usepackage{cite}
\usepackage{amsmath,amssymb,amsfonts}
\usepackage{algorithmic}
\usepackage{graphicx}
\usepackage{textcomp}
\usepackage{lineno}
\modulolinenumbers[5]
\usepackage{booktabs, multirow} 
\usepackage{soul}
\usepackage[table]{xcolor} 
\usepackage{changepage,threeparttable}
\usepackage{amsmath}
\usepackage{amsthm}
\usepackage{graphicx}
\usepackage{mathrsfs}
\usepackage{graphicx}
\usepackage{rotating}
\usepackage{stackrel}
\usepackage{cancel}

\usepackage{tikz}
\usetikzlibrary{arrows.meta, positioning, shapes, decorations.pathreplacing, calc}

\usepackage{amsmath, amssymb, bbm, xspace}
\usepackage{epsfig}
\usepackage{longtable}
\usepackage{color}
\usepackage{mathrsfs}
\usepackage{comment}
\usepackage{ifthen}
\newboolean{showcomments}
\setboolean{showcomments}{true}
\def\sthat{\ {\rm such\ that}\ }
\usepackage{courier}
\usepackage{xcolor}
\usepackage{todonotes}
\usepackage[framemethod=tikz]{mdframed}
\usepackage{lineno}
\newmdenv[leftmargin=\dimexpr-0.4em, innerleftmargin=0.5em,
rightmargin=\dimexpr-0.4em, innerrightmargin=0.5em,
linewidth=2pt,linecolor=red, topline=false, bottomline=false,
innertopmargin=0pt,innerbottommargin=0pt,skipbelow=0pt,skipabove=0pt,%
]{notex}

\newenvironment{note}%
{\vskip\dimexpr\dp\strutbox-\prevdepth\relax\notex\strut\ignorespaces}%
{\xdef\notetpd{\the\prevdepth}\endnotex\vskip-\notetpd\relax}

\let\oldtodo\todo

\makeatletter%
\DeclareDocumentCommand{\todo}{ O{} +g +d<> }{%
		\setlength{\marginparwidth}{1.5cm}%
	\IfNoValueTF{#2}{\relax}{%
		\oldtodo[caption={#2},size=\scriptsize,#1]{\renewcommand{\baselinestretch}{0.8}\selectfont\sffamily#2\par}%
	}%
	\IfNoValueTF{#3}{\relax}{%
		\IfNoValueTF{#2}{
			\begin{note}%
				\begin{internallinenumbers}%
					\indent%
					#3%
				\end{internallinenumbers}%
			\end{note}%
		}{
			\vspace{-0\baselineskip}%
			\begin{note}%
				\begin{internallinenumbers}%
					\indent%
					#3%
				\end{internallinenumbers}%
			\end{note}%
		}%
	}%
}%
\makeatother
\usepackage{soul}

\newcommand{\hlc}[2][yellow]{{%
		\colorlet{foo}{#1}%
		\sethlcolor{foo}\hl{#2}}%
}

\newcommand{\removetodo}[2]{\todo[color=pink]{\textbf{delete:} ``#1'' #2}\hlc[pink]{#1}}
\newcommand{\inserttodo}[1]{\todo[color=green!40]{\textbf{insert:} #1}}

\newcommand{\hltodoy}[2]{\todo[color=yellow!40]{#2}\hl{#1} }

\newcommand{\hltodoc}[3]{\todo[color=#3!40]{#2}\hlc[#3]{#1} }

\newcommand{\hltodo}[2]{\todo[color=orange!40]{#2}\hlc[orange!40]{#1} }
\newcommand{\replacetodo}[2]{\todo[color=pink!40]{\textbf{replace with:}``#2'' }\hl{#1} }

\usepackage{marginnote}
\newcommand{\todol}[1]{{%
		\let\marginpar\marginnote
		\reversemarginpar
		\renewcommand{\baselinestretch}{0.8}%
		\todo{#1}}}

\newcommand{\inserttodol}[1]{{%
		\let\marginpar\marginnote
		\reversemarginpar
		\renewcommand{\baselinestretch}{0.8}%
		\inserttodo{#1}}}

\newcommand{\removetodol}[2]{{%
		\let\marginpar\marginnote
		\reversemarginpar
		\renewcommand{\baselinestretch}{0.8}%
		\removetodo{#1}{#2}}}

\newcommand{\hltodol}[2]{{%
		\let\marginpar\marginnote
		\reversemarginpar
		\renewcommand{\baselinestretch}{0.8}%
		\hltodo{#1}{#2}}}

\newcommand{\replacetodol}[2]{{%
		\let\marginpar\marginnote
		\reversemarginpar
		\renewcommand{\baselinestretch}{0.8}%
		\replacetodo{#1}{#2}}}

\newcommand{\hltodoyl}[2]{{%
		\let\marginpar\marginnote
		\reversemarginpar
		\renewcommand{\baselinestretch}{0.8}%
		\hltodoy{#1}{#2}}}

\newcommand{\hltodocl}[3]{{		\let\marginpar\marginnote
		\reversemarginpar
		\renewcommand{\baselinestretch}{0.8}%
		\hltodoc{#1}{#2}{#3}}}

\newtheorem{theorem}{Theorem}[section]

\newtheorem{proposition}[theorem]{Proposition}

\newtheorem{corollary}[theorem]{Corollary}

\newtheorem{definition}{Definition}[section]

\def\bkE{{\rm I\kern-.17em E}}
\def\bk1{{\rm 1\kern-.17em l}}
\def\bkD{{\rm I\kern-.17em D}}
\def\bkR{{\rm I\kern-.17em R}}
\def\bkP{{\rm I\kern-.17em P}}

\def\Cbb{{\mathbb{C}}}

\def\bkZ{{\bf{Z}}}

\def\bkE{{\rm I\kern-.17em E}}
\def\bk1{{\rm 1\kern-.17em l}}
\def\bkD{{\rm I\kern-.17em D}}
\def\bkR{{\rm I\kern-.17em R}}
\def\bkP{{\rm I\kern-.17em P}}

\makeatletter
\newcommand{\pushright}[1]{\ifmeasuring@#1\else\omit\hfill$\displaystyle#1$\fi\ignorespaces}
\newcommand{\pushleft}[1]{\ifmeasuring@#1\else\omit$\displaystyle#1$\hfill\fi\ignorespaces}
\makeatother

\def\bkZ{{\bf{Z}}}
\def\b12{(\beta_1,\beta_2)}

\newenvironment{proofarg}[1][]{\noindent\hspace{2em}{\itshape Proof #1: }}{\hspace*{\fill}~\qed\par\endtrivlist\unskip}
\newenvironment{example}{{\noindent \bf Example}}{\hfill $\square$\hspace{-4.5pt}\vspace{6pt}}
\newcounter{example}
\renewcommand{\theexample}{\thesection.\arabic{example}}

\newcounter{remark}
\renewcommand{\theremark}{\thesection.\arabic{remark}}

\newenvironment{remark}{{\noindent \it Remark: }}{\hfill $\square$}

\def\indep{\perp\!\!\!\!\perp}

\newlength{\noteWidth}
\long\def\notes#1{\ifinner
{\tiny #1}
\else
\marginpar{\parbox[t]{\noteWidth}{\raggedright\tiny #1}}
\fi\typeout{#1}}

 \def\notes#1{\typeout{read notes: #1}} 

\newcommand{\ie}{i.e.\@\xspace} 
\newcommand{\eg}{e.g.\@\xspace} 
\newcommand{\etal}{et al.\@\xspace} 

\newcommand{\Real}{\ensuremath{\mathbb{R}}}

\def\OPT{{\rm OPT}}

\def\Cbb{\mathbb{C}}

\def\Cbb{{\mathbb{C}}}

\def\Nbb{{\mathbb{N}}}

\def\spose#1{\hbox to 0pt{#1\hss}}

\def\text #1{\hbox{\quad#1\quad}}

\def\nthinsp{\mskip -2   mu}

\def\P{_{\scriptscriptstyle P}}
\def\R{_{\scriptscriptstyle R}}
\def\S{_{\scriptscriptstyle S}}

\def\Y{_{\scriptscriptstyle Y}}

\def\superstar{^{\raise 0.5pt\hbox{$\nthinsp *$}}}
\def\SUPERSTAR{^{\raise 0.5pt\hbox{$*$}}}

\def\lamstarT {\lambda^{\raise 0.5pt\hbox{$\nthinsp *$}T}}

\let\forallnew\forall
\renewcommand{\forall}{\forallnew\ }
\let\forall\forallnew

		\def\bkE{{\rm I\kern-.17em E}}
		\def\bk1{{\rm 1\kern-.17em l}}
		\def\bkD{{\rm I\kern-.17em D}}
		\def\bkR{{\rm I\kern-.17em R}}
		\def\bkP{{\rm I\kern-.17em P}}
		\def\bkY{{\bf \kern-.17em Y}}
		\def\bkZ{{\bf \kern-.17em Z}}
		\def\bkC{{\bf  \kern-.17em C}}

{\begin{list}{}%
         {\setlength{\leftmargin}{#1}}%
         \item[]%
}
{\end{list}}

		\def\bsp{\begin{split}}
		\def\beq{\begin{eqnarray}}
		\def\bal{\begin{align*}}
		\def\bc{\begin{center}}
		\def\be{\begin{enumerate}}
		\def\bi{\begin{itemize}}
		\def\bs{\begin{small}}
		\def\bS{\begin{slide}}
		\def\ec{\end{center}}
		\def\ee{\end{enumerate}}
		\def\ei{\end{itemize}}
		\def\es{\end{small}}
		\def\eS{\end{slide}}
		\def\eeq{\end{eqnarray}}
		\def\eal{\end{align*}}
		\def\esp{\end{split}}
		\def\qed{ \vrule height7.5pt width7.5pt depth0pt}  

	\def\cp2problem#1#2#3#4{\fbox
		 {\begin{tabular*}{0.9\textwidth}
			{@{}l@{\extracolsep{\fill}}l@{\extracolsep{6pt}}l@{\extracolsep{\fill}}c@{}}
				#1 & & $#4 $
			\end{tabular*}}}
\def\z{\phantom 0}

		\def\bkE{{\rm I\kern-.17em E}}
		\def\bk1{{\rm 1\kern-.17em l}}
		\def\bkD{{\rm I\kern-.17em D}}
		\def\bkR{{\rm I\kern-.17em R}}
		\def\bkP{{\rm I\kern-.17em P}}

		\def\bkZ{{\bf{Z}}}

\newcommand {\beeq}[1]{\begin{equation}\label{#1}}
\newcommand {\eeeq}{\end{equation}}
\newcommand {\bea}{\begin{eqnarray}}
\newcommand {\eea}{\end{eqnarray}}

\def\texitem#1{\par\smallskip\noindent\hangindent 25pt
               \hbox to 25pt {\hss #1 ~}\ignorespaces}

\def\bsp{\begin{split}}
		\def\beq{\begin{eqnarray}}
		\def\bal{\begin{align*}}
		\def\bc{\begin{center}}
		\def\be{\begin{enumerate}}
		\def\bi{\begin{itemize}}
		\def\bs{\begin{small}}
		\def\bS{\begin{slide}}
		\def\ec{\end{center}}
		\def\ee{\end{enumerate}}
		\def\ei{\end{itemize}}
		\def\es{\end{small}}
		\def\eS{\end{slide}}
		\def\eeq{\end{eqnarray}}
		\def\eal{\end{align*}}
		\def\esp{\end{split}}
		\def\qed{ \vrule height7.5pt width7.5pt depth0pt}  

\usepackage{amsmath, amssymb, xspace}
\usepackage{epsfig}
\usepackage{longtable}
\usepackage{color}
\usepackage{mathrsfs}
\usepackage{subfig}
\def\BibTeX{{\rm B\kern-.05em{\sc i\kern-.025em b}\kern-.08em
		T\kern-.1667em\lower.7ex\hbox{E}\kern-.125emX}}

	\def\R{\mathbb{R}}
	\def \E{\mathbb{E}}
	\def \P{\mathcal{P}}

	\def \NS{\mathcal{NS}}
	\def \Loc{\mathcal{L}}
		
		\def\DPI{\mathcal{DPI}}

	\def\S{\mathcal{S}}
	\def\X{\mathcal{X}}
	\def\Y{\mathcal{Y}}
	\def\Sh{\mathcal{\hat{S}}}
		\def\Zcal{\mathcal{Z}}

	\def\channel{P_{Y | X}}
	\def\Kchannel{P_{Y^k | X^k}}

		\def\h{h(x, \hat{s} |  s, y)}
	\def\f{f(x | s)}
	\def\g{g(\hat{s} | y)}

	\def\ug{g_{\hat{S} | Y}}
	\def \uf{f_{X | S}}

	\newcommand{\Cl}[1]{\mathbf{L}_{#1}} 
	\newcommand{\dpi}[1]{\mathbf{DPI}_{#1}}
	\newcommand{\noSi}[1]{\mathbf{NS}_{#1}}

	\newcommand{\eqos}[1]{\mathrel{\overset{\text{#1}}{=}}}

	\def\z{s}
	\def\zii{y}
	\def\u{x}
	\def\uii{\hat{s}}

	\def\F{f_k(x^k | s^k)}
	\def\G{g_k(\hat{s}^k | y^k)}
	\def \H{h_k(x^k, \hat{s}^k |  s^k, y^k)}

\begin{document}
	\title{No Coding Advantage Implies no No-signaling Advantage
		\thanks{The first author is supported by Prime Minister's Research Fellowship.}}

	\author{\IEEEauthorblockN{ Apurva Dhingra}
		\IEEEauthorblockA{\textit{Centre for Machine Intelligence and Data Science,} \\
			\textit{Indian Institute of Technology Bombay}\\
			Mumbai, India \\
			apurva.dhingra@iitb.ac.in}

		\and
		\IEEEauthorblockN{ Ankur A. Kulkarni}
		\IEEEauthorblockA{\textit{Centre for Systems and Control} \\
			\textit{Indian Institute of Technology Bombay}\\
		Mumbai, India \\
			kulkarni.ankur@iitb.ac.in}

	}

	\maketitle

	\begin{abstract}
Uncoded transmission is generally known to perform significantly worse than coded transmission, a phenomenon we call the \textit{coding advantage}. However, in point-to-point communication, if the source and channel are probabilistically matched, uncoded transmission is optimal at every finite blocklength. We show a somewhat unusual connection between the optimality of uncoded transmission and the benefits of nonlocal resources such as quantum entanglement. Specifically, we show that the optimality of uncoded transmission also implies that there is no advantage in using no-signaling assisted and entanglement assisted codes, for any finite blocklength. The result hinges on showing that every no-signaling assisted code satisfies the data processing inequality.


	\end{abstract}


	\section{Introduction}

    Ever since its the earliest formulations, information theory has relied on \textit{block codes}, codes that encode multiple symbols simultaneously, thereby exploiting the associated concentration phenomena, to strictly outperform the uncoded problem. We call this the \textit{coding advantage}.
%
%
However, Gastpar \etal  \cite{gastpar2003code} showed that there are simple conditions under which the optimal value of the uncoded problem matches that of the coded problem for \textit{every} finite blocklength. Specifically, if the source and the channel are `probabilistically matched', there is no coding advantage. The conditions for probabilistic matching are derived from the first order optimality conditions associated with the single-letter optimization formulations of the rate-distortion function, the capacity-cost function and the data processing inequality (DPI). 

	Our goal in this paper is to bring to light a somewhat unusual connection: in point-to-point communication, the absence of a coding advantage also implies for any blocklength the absence of advantages from any \textit{nonlocal} resource~\cite{scarani2019bell}, such as quantum entanglement. The most general nonlocal resource is a \textit{no-signaling code}: a conditional distribution on the outputs of the sender and receiver given their inputs, with the property that their outputs are respectively conditionally independent of the other's input given their own input. Entanglement assistance is a special case of this formalism. Thus, for probabilistically matched source-channel pairs, any amount of quantum resources produce no improvement in performance, for any blocklength. To the best of our knowledge this connection has not been established, or even explored in the literature. As a corollary we also obtain that entanglement does not increase the capacity of a classical channel for communication of a classical source (a fact previously known from \cite{matthews2012linear}).

We generalize the standard notion of an encoder and decoder, which we refer to as a \textit{local} strategy, to consider a hierarchy of strategic classes: entanglement assisted, no-signaling (NS) assisted, DPI based strategy. An entanglement assisted strategy is one in which a (possibly) entangled joint quantum state is shared between the sender and receiver, and their outputs are generated by the outcome of a measurement on this joint state. The set of no-signaling strategies is as described above, and forms a larger set than that of entanglement assisted strategies. A DPI based strategy is one that satisfies the DPI. The performance of the communication system is measured by a weighted combination of a channel input cost and a distortion. We say an NS or entanglement assisted advantage occurs when the performance strictly improves as compared to that of local strategy. All our results hinge on a the following finding: every NS assisted strategy satisfies the DPI.


		The `no-signaling condition' originated in physics as a universal constraint: it prevents information from traveling faster than the speed of light (or instantaneously) between physical systems \cite{scarani2019bell}. NS codes have made an appearance in classical communication on multiple occasions, albeit indirectly. Matthews~\cite{matthews2012linear} showed 
		 that the channel coding converse of Polyanskiy \etal~\cite{polyanskiy2010channel} is obtainable by lower bounding the problem using NS codes.
		\cite{jose2017linearIT} showed that in fact all  state-of-the-art converses for joint source-channel coding can be obtained through a linear programming relaxation that is identical to a no-signaling code. 
		These results essentially show that NS codes are \textit{asymptotically} tight for the above problems, and that any NS advantage does not manifest in asymptotic quantities (such as capacity). Our result sharpens these findings: for systems where the optimal performance is independent of blocklength, there is strictly no NS advantage.


		On the contrary, there are positive result of NS or entanglement assisted advantage, in problems with hidden or asymmetric information between terminals. \cite{quek2017quantum} showed improvement in channel capacity on interference channel. \cite{leditzky2020playing}, \cite{seshadri2023separation}, showed that using NS assistance in multi access channel improved channel capacity. \cite{fawzi2024broadcast} extended this question to broadcast channels, and \cite{yao2025can} found an NS advantage in the channel coding problem. \cite{yao2026virtual} showed NS advantage in a non-causal channel state information at the transmitter (CSIT).
There are examples of quantum advantage or NS advantage in other fields such as the foundational work of CHSH game \cite{clauser1969chsh}; problems in decentralized control such as \cite{deshpande2026quantum} 
 and partially observed Markov decision processes \cite{anantharam2025quantum}.




	The paper is organized as follows. In Section \ref{sec:back}, we formulate our problem.
In Section \ref{sec:Main result} we show that every NS assisted strategy satisfies DPI. The implication for uncoded transmission is shown in \ref{sec:result}. We end with conclusion section \ref{sec: conclusion}.

	\section{Problem Formulation}\label{sec:back}
	\subsection{Notation}
All random variables in this paper are discrete, and
are situated on a probability space $(\Omega, \mathcal{F}, \P)$;  
the expectation is denoted by $\mathbb{E}$. We use capital letters $X$ for denoting the random variable and small letters $x$ for their realizations. $P_X$ denotes the probability distribution of random variable $X$; sometimes $P_X(x)$ is abbreviated as simply $P(x)$.
	We denote conditional probability distribution of $X$ given $Y$ as $\channel$. We denote KL divergence between conditional distributions $ \channel( \cdot | x)$ and $Q_{Y | Z}(\cdot | z)$ as  $D(\channel( \cdot | x) \| Q_{Y | Z}(\cdot | z)) $.
		We represent sets using calligraphic letters ($\mathcal{NS}, \mathcal{L}$). Let $\P(\Y|\X)$ be the set of all conditional distributions on $ \Y$ given a random variable taking values in $ \X$.  We denoted optimization problems using bold letters, \eg, $\Cl{}$, and their optimal values as $\OPT(\Cl{} )$. We denote the trace of a matrix $A$ as $\textrm{Tr}(A)$, and tensor product as $\otimes$. We use superscript $s^k$ to denote all components from $s_1$ to $s_k$; here
        $s_k$ denotes the $k$-th component.
		 We use $X \indep Y|S$ to denote that $X,Y$ are independent of each other given $S$.

	\subsection{Source-channel matching}\label{sec:info_th}

\begin{figure}[h!]
		\centering
		\begin{tikzpicture}[
			node distance=1 cm,
			block/.style={rectangle, draw, minimum width=0.8 cm, minimum height=0.8cm, align=center, fill=blue!10},
			sumnode/.style={circle, draw, minimum size=0.8cm, fill=white, inner sep=0pt},
			arrow/.style={-{Stealth[length=2mm]}, thick},
			label/.style={font=\small}
			]

			\node (z1) {};
			\node[block, right=of z1] (gamma1) {$f$};
			\node[block, right=of gamma1] (channel) {$P_{Y | X}$};
			\node[block, right=of channel] (gamma2) {$g$ };
			\node[right=of gamma2] (u2) {};

			\draw[arrow] (z1) -- node[above] {$\S $} (gamma1);
			\draw[arrow] (gamma1) -- node[above] {$\mathcal{X}$} (channel);
			\draw[arrow] (channel) -- node[above] {$\mathcal{Y}$} (gamma2);
			\draw[arrow] (gamma2) -- node[above] {$\mathcal{\hat{S}}$} (u2);

		\end{tikzpicture}
		\caption{Flowchart of a communication system}
		\label{fig:flowchart1}
	\end{figure}
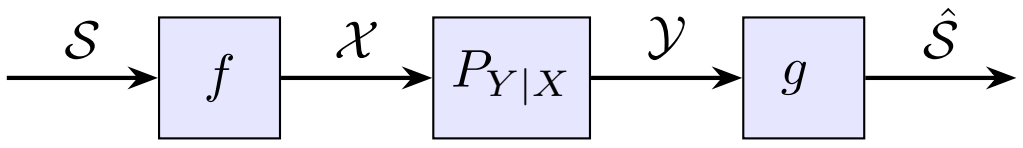

	Consider a communication system as shown in Fig \ref{fig:flowchart1}. It consists of a source, channel, code and cost as described below. A source generates a message $S$ from $\S$, with probability $P_S(S)$. This is encoded by $f : \S \to \X$ to create a codeword $X \in \X$. Each codeword $X$ is transmitted through a channel to produce $Y \in \Y $ with probability $\channel(Y|X)$. A decoder $g : \Y \to \Sh$ maps the received code $Y$ to a decoded message $\hat{S}$.

	We assume that the symbols produced by the source are i.i.d. and the channel is memoryless.
	The communication system has two metrics of performance : i) a \textit{distortion measure} $d : \S \times \Sh \to \R_{\geq 0}$, ii) a channel \textit{cost} $\rho : \X \to \R_{\geq 0}$.

A $k$-block encoder is a map  $f_k : \S^k \to \X^k$, and $k$-block decoder is a map $g_k: \Y^k \to \Sh^k$.
	Let the average distortion and cost incurred by  $f_k, g_k$ be given as, 
	\begin{align}
		\Delta_k = \frac{1}{k} \sum_{i}^k\E[d(S_i, \hat{S}_i)],\qquad \Gamma_k =\frac{1}{k} \sum_{i}^k \E[\rho(X_i)].
	\end{align}
	Consider the following optimization problem,
		\begin{align}
		\min_{f_k, g_k } \frac{1}{k} \sum_{i=1}^k \E \left[ d(S_i, \hat{S}_i)+ \lambda \rho(X_i) \right], \tag{$\Cl{k}$}
	\end{align}
	where $\lambda > 0$.
	Clearly, $\OPT(\Cl{k}) \leq \OPT(\Cl{1}), \forall  k$, and the inequality is in general strict.  The latter strictness is what we refer to as the \textit{coding advantage}. 
	Thus, if $f, g$ is a solution of $\Cl{1}$, then $f^{\otimes k }, g^{\otimes k }$, where $f^{\otimes k }(s_1, \hdots, s_k) := (f(s_1), \hdots , f(s_k))$ and $g^{\otimes k }(y_1, \hdots, y_k) := (g(y_1), \hdots , g(y_k))$, are in general not optimal for $\Cl{k}$.
	However, if the source and channel are \textit{matched}, then the coding advantage vanishes, and uncoded transmission suffices. This shown by \cite{gastpar2003code} in Theorem 6 (part i)) as follows,

		\begin{theorem}[Th 6, (i), \cite{gastpar2003code}] \label{th:gastpar_main}
	
		If for a single-letter code $(f,g)$ the following holds,
		\begin{align}
			 0<I(S;\hat{S}) = I(X;Y)< C_0, \label{eq:DPI_equality}
			 \end{align} and $ \forall k, f^{\otimes k }, g^{\otimes k }$ is optimal for $\Cl{k} $, 
			 then $\rho(x)$ and $d(s, \hat{s})$ are given by,
		\begin{align}\label{eq:gast_rho_d}
			\lambda \rho(x) \equiv c D(P_{Y | X}(\cdot | x) || P_{Y}(\cdot)) + \rho_0 \nonumber \\
			d(s, \hat{s}) \equiv - c \log_2(P(s | \hat{s})) + d_0(s).
		\end{align}
		where $c>0$, $\rho_0$ are constants, $d_0 : \S \to \R$ is an arbitrary function, and $C_0$ is unconstrained channel capacity as defined in \eqref{eq:capacity},
        \begin{align}\label{eq:capacity}
            C_0 = \max_{P(X,Y) : P(Y|X) = \channel(y|x)} I(X;Y).
        \end{align}
		\end{theorem}
			
        \begin{remark}
            We note the slight disparity between our formulation and that in  \cite{gastpar2003code}. The latter considers  Pareto optimality between $\Delta_k,\Gamma_k$, which is invariant to arbitrary and independent scaling of $\rho,d$. For our formulation, $d$ and $\lambda \rho$ have to be scaled simultaneously. Therefore, the constant $c$ in \eqref{eq:gast_rho_d} is the same for both expressions.
        \end{remark}

	\subsection{ Strategic classes}

	Let $\Zcal^k := \S^k \times \X^k \times \Y^k \times \Sh^k$, and the random variable $Z^k \in \Zcal^k$ denotes the tuple $( S^k, X^k, Y^k, \hat{S}^k)$.
	Notice that $\Cl{k}$ is equivalent to
	\begin{align}
			\min_{Q_k \in \Loc_k}  \frac{1}{k} \sum_{i=1}^k \E \left[ d(S_i, \hat{S}_i)+ \lambda \rho(X_i) \right] 
			\tag{$\Cl{k}$}
		\end{align} 
		where ${\Loc_k}$ is the set of distributions given as,
		\begin{align}\label{eq:Q_local_k_distri}
		&\Loc_k = \{ Q_k | \exists \ f_k \in \P(\X^k| \S^k), g_k \in \P(\Sh^k | \Y^k), \sthat \    \nonumber \\
		&Q_k(z^k)  \equiv P_S(\z^k) \F \Kchannel(\zii^k | \u^k) \ \G \}, 
		\end{align} 
		and the expectation $\E$ in $\Cl{k}$ is over the joint distribution $Q_k$. We call $\Loc_k$  the set of \textit{local} strategies. Note $\Loc_k$ is a non-convex set (see \cite{kulkarni2015optimizer} for details).


	Let $\NS(\X^k, \Sh^k| \S^k, \Y^k) \subseteq \P(\X^k, \Sh^k| \S^k, \Y^k)$ be the set of conditional distributions $h_k$ for which there exist $f_k \in \P(\X^k| \S^k), \  g_k \in \P(\Sh^k | \Y^k)$ such that $h_k$  satisfies the following,
		\begin{align}\label{eq:k_ns_st}
		\sum_{x^k \in \X^k}  \H &\equiv \G  \nonumber \\
		\sum_{\hat{s}^k \in \Sh^k}  \H  &\equiv \F.
	\end{align}
	Such conditional distributions are called  \textit{no-signaling} codes.
	\eqref{eq:k_ns_st} says that the distribution $h_k$ is such that $X^k \indep Y^k | S^k$ and $\hat{S^k} \indep S^k | Y^k$.
	The set of resulting  \textit{no-signaling strategies} is defined as,
	\begin{align}
		&\NS_k = \{ Q_k | \exists \ h_k \in \NS(\X^k, \Sh^k| \S^k, \Y^k) \sthat \nonumber \\
		&Q_k(z^k)  \equiv P_{S^k}(\z^k)  \H   \Kchannel(\zii^k | \u^k)
		\}.
	\end{align}
Clearly, $h_k(z^k)\equiv f_k(x^k|s^k) \cdot g_k(\hat{s}^k|y^k)$ is a no-signaling code; but $\NS_k$ is strictly larger than $\Loc_k$; elements of $\NS_k \backslash \Loc_k$ are \textit{nonlocal} strategies.

	We now define \textit{entanglement assisted} codes. 
	Let  $\mathcal{EA}(\X^k, \Sh^k| \S^k, \Y^k) \subseteq \P(\X^k, \Sh^k| \S^k, \Y^k)$ be the set of conditional distributions $h_k$ for which there exists:  $m,n\in \Nbb$, Hilbert spaces $\mathcal{H}_{\S^k} , \mathcal{H}_{\Y^k}$ with dimensions $m,n$ resp., a density matrix $\theta^k \in \Cbb^{m \times n}$ and POVMs $\ \{M_{\u^k}(\z^k)\}_{\u^k}, \{N_{\uii^k}(\zii^k)\}_{\uii^k}$ for each $s^k \in \S^k$ and $y^k \in \Y^k$. An entanglement assisted code $h_k$ can be written as,
	\begin{align}\label{eq:qauntum_st_cont}
		\H \equiv \textrm{Tr}(\theta^k M_{\u^k}(\z^k) \otimes N_{\uii^k}(\zii^k))
	\end{align}
	We refer the reader to \cite{nielsen2000quantum} for more details.
 \textit{Entanglement assisted} strategies are
	\begin{align}
		&\mathcal{EA}_k = \{Q_k | \exists \ h_k \in  \mathcal{EA}(\X^k, \Sh^k| \S^k, \Y^k) \sthat \nonumber \\
		&Q_k(z^k) \equiv  P_S(\z^k)    \Kchannel(\zii^k | \u^k) \H
		\}
		\end{align}
	Finally, we define $\DPI_k$ as the set of strategies that satisfy the data processing inequality,
	\begin{align}\label{eq:constraint_dpi}
		\DPI_k := \{Q_k \in \P(\Zcal^k) |  I(S^k;\hat{S^k}) \leq I(X^k;Y^k)\},
	\end{align}
	where the mutual information is under the joint distribution $Q_k$. 	Notice that $\DPI_k$ is not defined operationally through a code.

\begin{figure}
		\centering
		\begin{tikzpicture}[scale=0.7]

			\draw[thick, fill=blue!10] (0,0) ellipse [x radius=3, y radius=2.0];
			\node at (1.1,1.5) {$\mathcal{NS}_k$};

			\draw[thick, fill=blue!20] (-0.4,0.1) ellipse [x radius=2.2, y radius=1.3];
			\node at (-1.8,0.6) {$\mathcal{EA}_k$};

			\draw[thick, fill=blue!40, draw=black!50!black]
			(-1.4,0.3) -- (-0.9,1.2) -- (-0.1,1.0) -- (0.2,0.3)
			-- (0.8,1.1) -- (1.5,0.5) -- (1.1,-0.5) -- (0.3,-0.8)
			-- (-0.2,-0.2) -- (-1.0,-0.9) -- (-1.6,-0.4) -- cycle;
			\node at (0,0) {$\mathcal{L}_k$};

		\end{tikzpicture}
		\caption{A schematic representation of no-signaling convex set and the geometry $\Loc_k \subseteq \mathcal{EA}_k \subseteq \NS_k$.}
			\label{fig1}
	\end{figure}
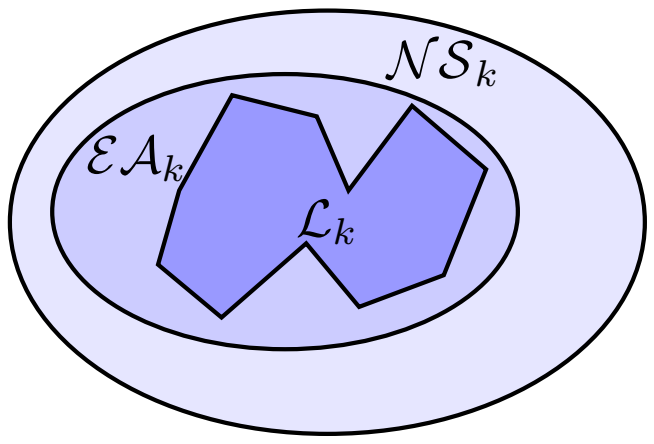

It is well know that $\Loc_k \subseteq \mathcal{EA}_k \subseteq \NS_k$ from \cite{popescu1994nonlocquantum}, \cite{deshpande2026quantum}, as shown in Fig \ref{fig1}. We also know that $\Loc_k \subseteq \DPI_k.$ The crux of our main contribution lies in showing that $\NS_k \subseteq \DPI_k$.
	Based on the above strategy classes, we define the following optimization problems,
	\begin{align}
		\min_{Q_k \in \DPI_k}
		&\frac{1}{k} \sum_{i=1}^k \E \left[ d(S_i, \hat{S}_i) + \lambda \rho(X_i) \right], \tag{$\dpi{k}$} \\
		\min_{Q_k \in \NS_k} &\frac{1}{k}\sum_{i=1}^k \E \left[ d(S_i, \hat{S}_i) + \lambda \rho(X_i) \right]   \tag{$\noSi{k}$} \\
		 \min_{Q_k \in \mathcal{EA}_k} &\frac{1}{k}\sum_{i=1}^k \E \left[ d(S_i, \hat{S}_i) + \lambda \rho(X_i) \right] 
		\tag{$\mathbf{EA}_k$}
	\end{align}

	We define \textit{no-signaling} and \textit{entanglement assisted} advantage as follows,
	 \begin{definition}
	 	If for some $k$, $ \OPT(\mathbf{EA}_k) <\OPT(\Cl{k})$, then we say that there is an \textit{entanglement assisted} advantage.
	 	If for some $k$, $\OPT(\noSi{k})<\OPT(\Cl{k})$, then we say that there is a \textit{no-signaling} (NS) advantage.
	 \end{definition}


	Our main contribution is in showing the following result:
	if $\OPT(\Cl{1}) = \OPT(\Cl{k})\forall k$ and the optimal $Q^* \in \Loc_1$ of $\Cl{1}$ satisfies \eqref{eq:DPI_equality}, then $\OPT(\noSi{k}) = \OPT(\mathbf{EA}_k) = \OPT(\Cl{k}) \  \forall \ k $. 
	In other words, whenever there is no coding advantage there is no NS or entanglement assisted advantage.

	\def \h{h(X, \hat{S} |  S, Y)}
	\def \f{f(X | S)}
	\def \g{g(\hat{S} | Y)}

	\def\z{S} \def\zii{Y} \def\u{X} \def\uii{\hat{S}}

	\def\F{f_k(X^k | S^k)}
	\def\G{g_k(\hat{S}^k | Y^k)}
	\def \H{h_k(X^k, \hat{S}^k |  S^k, Y^k)}

	\section{No Signaling and Data Processing Inequality}\label{sec:Main result}
	We first show a key result of this paper, namely that all NS assisted strategies satisfy the DPI.



		\begin{proposition}\label{prop:dpi_ns_relation}
		Consider any source with distribution $P_S$ and any channel $\channel$. For any $Q \in \NS_1$ the DPI holds, \ie,
		\begin{align}
			I(\z;\uii) \leq I(\zii;\u). \label{eq:dpimain}
		\end{align}
	\end{proposition}
	\begin{proof}
			Notice that if $Q \in \NS_1$, there exists $h \in \NS(\X, \Sh| \S, \Y)$ such that 
			\begin{align}\label{eq:q_ns}
			Q(z)  \equiv P_S(s)  h(x, \hat{s}|s,y)   \channel(y | x)
			\end{align}
			Summing over $\hat{s} \in \Sh$ in \eqref{eq:q_ns}, we get
			$Q(s, x,y) \equiv P_S(s) \ f(x|s) \   \channel(y | x) $, where $f$ is from \eqref{eq:k_ns_st}. Thus, $\z \to \u \to \zii$ forms a Markov chain.
            			Summing over $y \in \Y$ in $Q(s, x,y)$ we get $Q(s, x) \equiv P_S(s) \ f(x|s) $ So, we have $Q_S(s) \equiv P_S(s)$ and $Q(x|s) \equiv f(x|s)$.

            Next, taking the conditional distribution $Q(\hat{s} | s, x, y)$, we get 
			\begin{align}\label{eq:shat_cond}
			Q(\hat{s} | s, x, y) f(x|s) \equiv h(x, \hat{s}|s,y).
			\end{align}


		Writing $I(\z;\uii, \zii)$ in two different ways, we get
		\begin{align}
			I(\z;\uii) &=  I(\z;\zii) + I(\z ; \uii | \zii) - I(\z; \zii | \uii) \nonumber \\
			& \leq I(\z;\zii) + I(\z ; \uii | \zii). \label{eq:dpi_step_1}
		\end{align}
 Now observe that,
		\begin{align}
			I(\z ; \uii | \zii) 
			&= \E_{\uii, \z, \zii}\left[ \log\left(\frac{Q(\uii |  \z,\zii)}{Q(\uii | \zii)} \frac{\g}{\g}\right)\right] \nonumber \\
			& =  \E[D\left( Q_{\uii | \z, \zii}(\cdot|S, Y) \ || \  \ug(\cdot| Y) \right) \nonumber \\
			& \quad - D\left( Q_{\uii | \zii}(\cdot| Y) \ || \  \ug(\cdot| Y) \right)] \label{eq:kl_remove}\\
			&\leq \E[D\left( Q_{\uii | \z, \zii}(\cdot|S, Y) \ || \  \ug(\cdot| Y) \right) \label{eq:dpi_step_2}
		\end{align}
		 \eqref{eq:dpi_step_2} follows from non-negativity of KL divergence.

Now sum \eqref{eq:shat_cond} over $x \in \X$ to get
\begin{equation}
    \sum_{x} 	Q(\hat{s} | s, x, y) f(x|s) \equiv  g( \hat{s}|y), \label{eq:g}
\end{equation}
where $g$ is as in \eqref{eq:k_ns_st}.
		We also know that
		\begin{align}
			\sum_{x} 	Q(\hat{s} | s, x, y)   Q(x|  s, y) \equiv Q(\hat{s} | s, y). \label{eq:q}
		\end{align}
Using \eqref{eq:g} and \eqref{eq:q}, we write, 
{
		\begin{align}
		 D(&Q_{\uii | \z, \zii} (\cdot | s,y)  ||   \ug(\cdot | s) ) = \sum_{\hat{s}} \left (\sum_x	Q(\hat{s} | s, x, y)   Q(x|  s, y)\right )
		 \nonumber \\ 
		 &   \times \left[ \log \left(\frac{ \sum_{x}Q(\hat{s} |  s,x,y)  Q(x | s,y)}{ \sum_{x} Q(\hat{s} | s, x, y) f(x|s)} \right) \right] \nonumber \\
		  &\leq \sum_{x, \hat{s}} Q(\hat{s} | s, x, y)   Q(x|  s, y)  \left[ \log \left(\frac{ Q(\hat{s} |  s,x,y)  Q(x | s,y)}{ Q(\hat{s} | s, x, y) f(x|s) } \right) \right] \label{eq:dpi_step_3}\\
		 &=     D\left(Q_{\u | \z, \zii} (\cdot | s, y)  \ || \  \uf  (\cdot | s) \right)   \label{eq:dpi_step_4}
		\end{align}}
		where we get \eqref{eq:dpi_step_3} using the log sum inequality. 


		Now, combining all the steps, using \eqref{eq:dpi_step_2} in \eqref{eq:dpi_step_1} followed by \eqref{eq:dpi_step_4}, we have,
		\begin{align*}
			I(\z;\uii)  
			& \leq I(\z;\zii) + \E \left[D\left( Q_{\uii | \z, \zii}(\cdot|S, Y) || \ug(\cdot| Y) \right) \right] \\
			&  \leq I(\z;\zii) + \E\left[D\left(Q_{\u | \z, \zii} (\cdot | S,Y)  \ || \  \uf  (\cdot | S) \right)\right]  \nonumber\\
			& \eqos{(a)} I(\z;\zii)  + \E \left[\log \left(\frac{Q(X | S,Y)}{ \f } \frac{Q(Y | S)}{Q(Y | S)} \right) \right]\\
			&\eqos{(b)} I(\z;\zii) + I(\zii ; \u | \z)  =  I(Y;X,S) \\
			&\eqos{(c)} I(Y;S|X) + I(\zii;\u) \\
			&\eqos{(d)} I(\zii;\u) 
		\end{align*} 
		in (a) note $Q(X|S) = \f$, so it simplifies to (b). Notice, in (c), $(\zii ; \z | \u) =0$, as $\z \to \u \to \zii$ forms a Markov chain, so (d) follows. 
	\end{proof}




We note that if $Q\in \Loc_1$, then $S\rightarrow X \rightarrow Y \rightarrow \Sh$. We then also get other data processing inequalities: in particular, $I(X;Y) \geq I(X;\hat{S})$, and other similar relations. But for $Q\in \NS_1$ we only claim the specific DPI \eqref{eq:dpimain}. It is not clear if the other data processing inequalities indeed hold.

\vspace{0.05in}
	Since Proposition \ref{prop:dpi_ns_relation} holds for any alphabet, we get the following corollary.

	\begin{corollary}\label{cor:dpi_ns_k}
		For any $Q_k \in \NS_k$ and for any channel $\Kchannel(\zii |  \u)$,  the DPI holds, \ie,
		\begin{align}
			I(S^k;\hat{S^k}) \leq I(X^k;Y^k).
		\end{align}
	\end{corollary}


	Next, we ask whether channel capacity can improve when NS assisted strategy is used for classical communication.
	\begin{corollary}
	Consider the transmission of a source $S$ drawn uniformly at random from $\S =\{1, \cdots, M\}$ where $M = 2^{nR}$ over $n$ uses of a discrete memoryless channel $P_{Y|X}$ with capacity $C_0$ using NS assisted strategies $Q_n(s, x^n, y^n, \hat s) \equiv P_S(s) h_n(x^n, \hat{s}| s, y^n) P_{Y^n|X^n}(y^n|x^n)$, where $h_n \in \NS(\X^n, \Sh| \S, \Y^n)$. If rate of transmission $R > C_0$, then $\forall \ Q_n$, the probability of error remains bounded away from zero. Hence, the capacity of NS assisted transmission is $C_0$.
	\end{corollary}
	\begin{proofarg}[Sketch]
		Let the capacity with NS assisted strategies be $C_0^{\NS}$. Since $\Loc_k \subseteq \NS_k, \forall k$, we have $ C_0^{\NS} \geq C_0$. From Proposition \ref{prop:dpi_ns_relation}, we know if $Q_n$ is an NS assisted strategy, then $I(\z;\uii) \leq I(\zii^n ;\u^n)$ holds under $Q_n$. Combining, channel capacity  $ C_0^{\NS} $ with DPI, we get,
		$$I(\z;\uii) \leq I(\zii^n;\u^n) \leq n C_0\leq n C_0^{\NS} .$$
		Using Fano's inequality, as in a standard classical communication problem~\cite{cover06elements}, we get the probability of error $P_e = P(S \neq \hat{S}) \geq 1 - \frac{C_0}{R} - \frac{1}{nR}$. Thus, when the rate $R > C_0$, the probability of error $P_e$ stays bounded above $0$. Thus, $C_0 =   C_0^{\NS} $.
	\end{proofarg}

	\section{Uncoded transmission and NS advantage}\label{sec:result}
 
We now come to the main message of this paper, relating the (lack of)  NS advantage to the (lack of) coding advantage. Using Corollary \ref{cor:dpi_ns_k}, we now have that $\Loc_k \subseteq \mathcal{EA}_k \subseteq \NS_k \subseteq \DPI_k$ for all $k$.
Recall the optimization problems $\dpi{k}, \ \noSi{k}, \ \mathbf{EA}_k$.
Combining all the optimization problems together we get, 
\begin{proposition}\label{prop:chain_inequality}
For all $k\in \Nbb$, we have
	\begin{align*}
		\OPT(\dpi{k}) \leq \OPT(\noSi{k}) &\leq \OPT({\mathbf{EA}_k})  \\
		& \leq \OPT(\Cl{k}) \leq \OPT(\Cl{1}).
	\end{align*}
\end{proposition}

We now give our main result.

\begin{theorem}\label{th:no ns}

	Suppose the following hold,
	\begin{enumerate}
	\item[A.]  there is no coding advantage, \ie, $  \OPT(\Cl{k}) = \OPT(\Cl{1}) \forall k$, 
	\item[B.]  the optimal $Q^* \in \Loc_1$ of $\Cl{1}$ satisfies \eqref{eq:DPI_equality}.
	\end{enumerate}

	Then, $ \OPT(\noSi{k}) = \OPT(\mathbf{EA}_k)= \OPT(\Cl{k}) \ \forall  \ k $,  \ie, there is no no-signaling assisted advantage and no entanglement assisted advantage.
\end{theorem}
\begin{proofarg}[Outline]
	We give the list of propositions required to prove the above theorem,
	\begin{itemize}
		\item[1.] Proposition \ref{prop:c1_dpi1}: If A. and B. holds,  then  $\OPT(\Cl{1}) =\OPT(\dpi{1}) $ .

		\item[2.] \vspace{0.05in}Proposition \ref{prop:dpi1_dpik}:
		If B. holds, then $\OPT(\dpi{1}) = \OPT(\dpi{k}) \forall k $.
		\end{itemize}
		Combining these results we have: if A. and B. hold, then $\OPT(\Cl{1}) = \OPT(\dpi{1}) = \OPT(\dpi{k}) \forall k$. Using Proposition \ref{prop:chain_inequality} with this, we get $ \OPT(\noSi{k}) = \OPT(\mathbf{EA}_k)= \OPT(\Cl{k}) \ \forall  \ k $.
\end{proofarg}

We now prove Proposition \ref{prop:c1_dpi1} and \ref{prop:dpi1_dpik}.
\begin{proposition}\label{prop:c1_dpi1}
If $\OPT(\Cl{1}) = \OPT(\Cl{k}) \forall k $ and the optimal $Q^* \in \Loc_1$ of $\Cl{1}$ satisfies \eqref{eq:DPI_equality}, then $Q^* $ is optimal for $\dpi{1}$. This implies that $\OPT(\Cl{1}) =\OPT(\dpi{1}) $.

\end{proposition}
\begin{proof}
	Clearly, $Q^* \in  \DPI_1$.
	We now show that $Q^*$ is also optimal for $\dpi{1}$. For convenience rewrite $\dpi{1}$ as a mathematical program with additional variables\footnote{Details can be found in  \cite{kulkarni2015optimizer}, see problem $\mathbf{C_N}$.} $Q_X(x), Q_{\hat{S}|S}(\hat{s}|s)$; with this the problem becomes independent of the original distribution $Q$. Write the Lagrangian of the implied $\dpi{1}$ problem, 
	\begin{align*}
		L &= \E \left[ d(S, \hat{S}) + \lambda \rho(X) \right] + \mu \left[  I(S;\hat{S}) - I(X;Y)\right] \\
		+& \nu \left( \sum_x Q_X(x) -1 \right) + \eta(s) \left( \sum_{\hat{s}} Q_{\hat{S}|S}(\hat{s}|s) -1 \right), \mu \geq 0
	\end{align*}
Notice that $I(S;\hat{S})$ is a function of only the newly introduced $Q_{\hat{S}|S}$ and likewise $I(X;Y)$ is a function of only $Q_X$. We now show that $Q_X=Q_X^*,Q_{\hat{S}|S}=Q^*_{\hat{S}|S}$ satisfy
	the following KKT conditions, \ie, there exists, $\mu\geq 0, \eta: \S \rightarrow \Real,\nu \in \Real$ such that
	\begin{align}
	&\lambda \rho(x) - \mu \left( D(P_{Y | X}(y | x) || Q^*_{Y}(y))  -1 \right) + \nu \equiv 0 \nonumber \\
	& P_S(s) \left( \mu \log\frac{Q^*_{S| \hat{S}}(s | \hat{s})}{P_{ S}(s)} + d(s, \hat{s}) \right)  + \eta(s) \equiv 0  \nonumber\\
	&\mu \left( I(S;\hat{S}) - I(X;Y)\right) = 0 ,    \mu  \geq 0. \ \label{eq:kkt_dpi1}
	\end{align}
	Since the optimal $Q^* $ satisfies \eqref{eq:DPI_equality}, then $\rho(x)$ and $d(s, \hat s)$ is given by \eqref{eq:gast_rho_d}. By substituting $\mu=c, \rho_0 = - (\nu + \mu), $ and $d_0(s) = \mu \log(P_S(s)) - \eta(s)/P_S(s)$ in  \eqref{eq:gast_rho_d}, we see that the KKT conditions of $\dpi{1}$ hold.
Next, the complementary slackness, \ie, $\mu ( I(S;\hat{S}) - I(X;Y)) = 0$ is satisfied due to \eqref{eq:DPI_equality}. 
\end{proof}


For any $Q \in \P(\Zcal)$, we denote $Q^{ \otimes k}(z^k) := \prod_{i} Q(z_i)$.

\begin{proposition}\label{prop:dpi1_dpik}
	Consider $Q^* \in \DPI_1$ that is optimal for $\dpi{1}$, satisfies \eqref{eq:DPI_equality}, then $Q_k = Q^{*\otimes k}$ is optimal for the problem $\dpi{k}$. This implies that the optimal values of the two problems are equivalent, \ie, $\OPT(\dpi{1}) =\OPT(\dpi{k})  \forall k$.
\end{proposition}
\begin{proofarg}[Sketch ]
		Let $Q_X^*, Q^*_{\hat{S}|S}$ be the optimal solution of $\dpi{1}$, and  $\mu, \nu, \eta(s)$ be the Lagrange multipliers of $\dpi{1}$, as in the proof of Proposition \ref{prop:c1_dpi1}. To check the feasibility of $Q_k = Q^{* \otimes k}$ in $ \DPI_k$, when $Q^* \in \DPI_1$, use the fact that the source is i.i.d and the channel is memoryless, whereby under $Q^{* \otimes k}$, we have  $I(S^k;\hat{S^k})  = k  I(S_1;\hat{S_1}) $ and $ I(X^k;Y^k) =  k I(X_1;Y_1)$.

	In $\dpi{k}$ consider the additional variables $Q_{X^k}(x^k), Q_{\hat{S}^k|S^k}(\hat{s}^k|s^k)$. We now show that
	{\footnotesize
	\begin{align}\label{eq:Q-x}
		Q_{X^k}(x^k) \equiv \prod_{i} Q^*_{X_i}(x_i) , Q_{\hat{S}^k|S^k}(\hat{s}^k|s^k) \equiv \prod_{i} Q^*_{\hat{S}_i|S_i}(\hat{s}_i|s_i),
	\end{align}
} satisfy the KKT conditions of $\dpi{k}$, \ie, there exists $\mu' \geq 0, \nu' \in \R, \eta': \S \rightarrow \R$ such that
	{\small
		\begin{align}
		&\frac{\lambda }{k}  \sum_i \rho(x_i) - \mu' \left( D(P_{Y^k | X^k}(y^k | x^k) || Q_{Y^k}(y^k))  -1 \right) + \nu' \equiv 0 , \nonumber \\
		& P_{S^k}(s^k) \left( \mu'\log\frac{Q_{S^k| \hat{S^k}}(s^k | \hat{s}^k)}{P_{ S^k}(s^k)} + \frac{1}{k} \sum_i  d(s_i, \hat{s_i}) \right)  + \eta'(s^k) \equiv 0 \nonumber \\
		&\mu' \left( I(S^k;\hat{S^k}) - I(X^k;Y^k)\right) \equiv 0 ,  \  \mu'  \geq 0 \label{eq:kkt_dpik}
	\end{align} }

	For \eqref{eq:Q-x}, note that  $D(P_{Y^k | X^k}(y^k | x^k) || Q_{Y^k}(y^k)) = \sum_i D(P_{Y_i | X_i}(y_i | x_i) || Q^*_{Y_i}(y_i))$ and $\log\frac{Q_{S^k| \hat{S^k}}(s^k | \hat{s}^k)}{P_{ S^k}(s^k)}  = \sum_i \log\frac{Q^*_{S_i| \hat{S_i}}(s_i | \hat{s}_i)}{P_{ S_i}(s_i)} $. By taking
	{ \small \begin{align*}
		  \mu'= \frac{\mu}{k}, \nu'= \nu + \mu \left( 1 - \frac{1}{k} \right), \eta'(s^k) = \frac{P_{ S^k}(s^k)}{k} \sum_i \frac{\eta(s_i)}{P_{ S_i}(s_i)},
		\end{align*} }
	 it follows that $Q_k $ solves $\dpi{k}$.
\end{proofarg}


	\section{Discussion and Conclusion}\label{sec: conclusion}

	In point-to-point communication problems, prior results show that NS assisted relaxations are asymptotically tight for joint source-channel coding problems (\eg \cite{jose2017linearIT}). Our results show that the NS assisted strategy cannot do better than local, in problems where uncoded transmission is enough, \ie NS strategies are exact when uncoded transmission is optimal. This result is possible because we showed that all NS assisted strategies satisfy DPI, \ie  $\NS_k \subseteq \DPI_k$ at every blocklength $k$.

Geometrically speaking, any local strategy trivially satisfies no-signaling condition, which implies that the optimal local strategy from $\Loc_k$ is a part of $\NS_k$. Our result, that there is no NS advantage when there is no coding advantage, implies that the optimal extreme point of $\NS_k$ coincides with the optimal extreme point of $\Loc_k$  for `probabilistically matched' source and channel pairs. On the other hand, if the  is source-channel pairs are unmatched or  the cost function is not of the joint source-channel coding type, then NS strategies can potentially give an advantage. 

	\bibliographystyle{plain}
	\bibliography{ref}

	\section{AI Statement}
	AI assistance was used as follows for the manuscript.
	\begin{itemize}
		\item The Figures (1 and 2) are drawn using AI, with the syntax of the tikzpicture environment in LaTeX. For both, the AI tool (deekseek) was given a prompt explaining the required diagram. Once the AI generated the output syntax, the author thoroughly verified and edited it as needed for correctness.
		\item An AI system (Grammarly) was used for editing and overall grammar verification.
	\end{itemize}
	The full responsibility for the content of the manuscript lies with the authors, including any mistakes or omissions.
\end{document}